\documentclass[aps,physrev,reprint,superscriptaddress,raggedbottom]{revtex4-2}
\usepackage{graphicx}
\usepackage{amsmath}
\usepackage{siunitx}
\usepackage{chemformula}
\usepackage{makecell}
\usepackage[hidelinks]{hyperref}

\begin{document}

\title{Suppression of laser damage in Th:CaF$_2$ for solid-state nuclear clocks}

\author{Fabian Schaden}
\email{fabian.schaden@tuwien.ac.at}
\author{Ira Morawetz}
\author{Felix Schneider}
\author{Adrian Leitner}
\affiliation{Institute for Atomic and Subatomic Physics, TU Wien, Stadionallee 2, 1020 Vienna, Austria}
\author{Thomas Riebner}
\affiliation{Institute for Atomic and Subatomic Physics, TU Wien, Stadionallee 2, 1020 Vienna, Austria}
\affiliation{BEV – Federal Office of Metrology and Surveying, Arltgasse 35, 1160 Wien, Austria}
\author{Luca {Toscani de Col}}
\author{Michael Bartokos}
\author{Anna-Sophie Berger}
\author{Martin Pressler}
\author{Kjeld Beeks}
\affiliation{Institute for Atomic and Subatomic Physics, TU Wien, Stadionallee 2, 1020 Vienna, Austria}
\author{Tomas Sikorsky}
\affiliation{Faculty of Mathematics and Physics, Charles University, Ke Karlovu 3, 121 16 Prague 2, Czech Republic}
\author{Thorsten Schumm}
\email{thorsten.schumm@tuwien.ac.at}
\affiliation{Institute for Atomic and Subatomic Physics, TU Wien, Stadionallee 2, 1020 Vienna, Austria}

\date{\today}

\begin{abstract}
Sustained optical interrogation of solid-state \ch{^{229}Th}:\ch{CaF2} nuclear clocks can generate absorptive color centers in the host crystal, progressively attenuating the \SI{148.4}{\nano\meter} clock signal. Here we characterize irradiation-induced transmission loss in \ch{^{232}Th}-doped and undoped VUV-grade \ch{CaF2} crystals between \SI{80}{\kelvin} and \SI{300}{\kelvin} under broadband vacuum ultraviolet (\ch{D2} lamp) and \SI{297}{\nano\meter} continuous-wave UV laser illumination. By comparing post-irradiation VUV transmission spectra before and after surface cleaning, we distinguish reversible residual gas condensation on cooled surfaces from permanent lattice damage. At room temperature, an incident VUV energy of approximately \SI{1}{\joule} causes significant transmission loss, and sub-bandgap \SI{297}{\nano\meter} laser exposure induces comparable degradation. Cooling the crystals suppresses measurable bulk damage in  both doped and undoped samples at all investigated temperatures between \SI{80}{\kelvin} and \SI{183}{\kelvin}. We attribute this protection to the thermal immobilization of interstitial H-centers, which promotes local recombination with F-centers and could provide a practical route to maintain optical transparency during long-term clock operation near the \SI{196(5)}{\kelvin} thermal zero-crossing point of the D-center clock transition.
\end{abstract}

\maketitle

\section{Introduction}

The first excited nuclear state of thorium-229 (\ch{^{229m}Th}) lies at an energy of approximately \SI{8.36}{\electronvolt} ($\lambda \approx \SI{148.4}{\nano\meter}$), making it the only known nuclear transition directly accessible to vacuum ultraviolet (VUV) lasers~\cite{Beeks:2021,Kraemer:2023,Tiedau:2024,Elwell:2024}. This transition enables an optical nuclear clock with reduced sensitivity to environmental perturbations and enhanced sensitivity to variations of fundamental constants and to ultralight dark matter~\cite{Peik:2003,Campbell:2012,Peik:2021,Beeks:2025}. Beyond isolated trapped ions~\cite{Campbell:2012,Yamaguchi:2024}, this can be realized via a solid-state approach by doping \ch{^{229}Th} into a VUV-transparent crystal, allowing the simultaneous interrogation of macroscopic nuclear ensembles without laser cooling~\cite{Peik:2003,Kazakov:2012}. Calcium fluoride (\ch{CaF2}) is a widely used host crystal because its \SI{11.8}{\electronvolt} electronic bandgap~\cite{Rubloff:1972} transmits \SI{148.4}{\nano\meter} radiation and suppresses internal conversion, resulting in a radiative isomer lifetime of roughly \SI{630}{\second}~\cite{Kraemer:2023,Hiraki:2024,Tiedau:2024}.

Following high-resolution VUV spectroscopy in \ch{^{229}Th}:\ch{CaF2}~\cite{Zhang:2024,Hiraki:2025,Ooi:2026}, continuous-wave (CW) absorption readout~\cite{Morawetz:2026} has enabled feedback-stabilized solid-state nuclear clocks~\cite{Toscani:2026,Huang:2026,Wang:2026}. Continuous operation exposes the crystal to sustained optical irradiation. Direct VUV interrogation uses CW \SI{148.4}{\nano\meter} powers from the sub-nanowatt level~\cite{Toscani:2026} up to $\approx$\SI{5}{\micro\watt} at the crystal~\cite{Huang:2026}, while VUV frequency combs can provide approximately \SI{200}{\micro\watt} distributed predominantly across off-resonant modes~\cite{Zhang:2024}. Proposed two-photon schemes instead rely on intense CW ultraviolet (UV) radiation near \SI{297}{\nano\meter}~\cite{Kraemer:2026}. Higher probe power reduces relative photon shot noise~\cite{Kazakov:2012,Toscani:2026,Huang:2026}, making stronger beams desirable for clock operation. Still, even at low optical powers, substantial incident energies can accumulate over weeks of operation. Although these photon energies lie below the \ch{CaF2} bandgap, preexisting impurities and defects can enable single-photon absorption~\cite{Guesmi:2025} that generates and separates F- and H-center pairs~\cite{Kalashnikov:2007,Rix:2011,Li:2020,Beeks:2022}. Under prolonged illumination, accumulated color centers progressively reduce VUV transmission, attenuating the signal and limiting clock stability.

Mitigating this degradation requires distinguishing bulk defect formation from surface and doping effects. In this work, we investigate radiation-induced transmission loss in thorium-doped and undoped VUV-grade \ch{CaF2} under broadband VUV (\ch{D2} lamp) and \SI{297}{\nano\meter} CW UV laser illumination for crystal temperatures between \SI{80}{\kelvin} and \SI{300}{\kelvin}. Combining VUV transmission spectroscopy with surface cleaning separates reversible residual gas adsorption from permanent bulk lattice damage. At room temperature, incident VUV energies on the order of \SI{1}{\joule} induce pronounced optical transmission loss, whereas cooling to \SI{183}{\kelvin} or below suppresses measurable defect accumulation in both doped and undoped crystals. These results motivate further studies near the \SI{196(5)}{\kelvin} zero-crossing temperature, where linear thermal frequency shifts vanish for the D-center clock transition~\cite{Higgins:2025,Ooi:2026}.

\section{Experimental Setup}

\begin{figure}[htbp]
    \centering
    \includegraphics[width=0.95\linewidth]{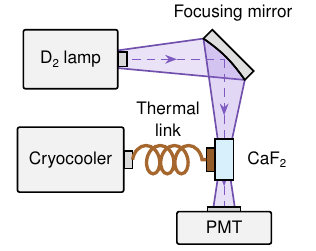}
    \caption{Schematic of the cryogenic VUV irradiation setup. Broadband radiation from a deuterium (\ch{D2}) lamp is focused by a toroidal mirror onto a \ch{CaF2} crystal inside a vacuum chamber, while a downstream photomultiplier tube (PMT) monitors beam alignment and transmitted power. The sample holder is cooled by a closed-cycle Stirling cryocooler connected via a flexible copper link to isolate mechanical vibrations.}
    \label{fig:setup}
\end{figure}

To investigate VUV-induced optical degradation and its suppression at low temperatures, we irradiated thorium-doped and undoped \ch{CaF2} crystals using a broadband deuterium (\ch{D2}) lamp (Hamamatsu L15094) with a prominent emission peak at \SI{160}{\nano\meter} (Fig.~\ref{fig:setup}). The beam was focused onto the sample surface by a \ch{MgF2}-coated toroidal aluminum mirror to a spot diameter of approximately \SI{1}{\milli\meter}. Inside a vacuum chamber, each crystal was cooled by a Stirling cryocooler (Sunpower CryoTel Cube) via a vibration damping copper link, with a resistive heater and a PT100 temperature sensor stabilizing the target temperature. A photomultiplier tube (PMT, Hamamatsu R6835) behind the crystal holder was used for beam alignment and, in the DC series, to monitor transmission during irradiation. Before and after each irradiation run, the crystals were transferred to a separate VUV spectrometer (McPherson 302) to measure their spectral transmission through a \SI{500}{\micro\meter} aperture~\cite{Beeks:2022,Schaden:2026}. For both irradiated and unirradiated samples, the statistical uncertainty in transmission was combined in quadrature with an estimated absolute systematic uncertainty of $\pm 0.05$.

Initial measurements were performed on an in-house grown \ch{^{232}Th}:\ch{CaF2} crystal (labeled DT) with a doping concentration of approximately \SI{1e19}{\per\centi\meter\cubed}~\cite{Beeks:2023b,Beeks:2022}. We chose \ch{^{232}Th} as a readily available substitute for \ch{^{229}Th} because of their similar chemical and electronic properties~\cite{Beeks:2022}. The sample was cut from a larger parent crystal and manually polished into a disk with a diameter of \SI{3.1}{\milli\meter} and a thickness of \SI{2}{\milli\meter}. This single sample was irradiated sequentially at three temperatures under a vacuum of approximately \SI{1e-6}{\milli\bar}. For each run, the crystal was exposed for roughly \SI{20}{\hour}, corresponding to a total incident optical energy of about \SI{1}{\joule}. The sample was first irradiated at \SI{90}{\kelvin}. Since post-irradiation spectroscopy revealed no measurable transmission loss, the same crystal was subsequently irradiated at \SI{183}{\kelvin} and finally at room temperature (\SI{300}{\kelvin}). As in situ transmission monitoring was not yet implemented during this initial series, the energy deposited in the DT crystal was not determined.

\begin{table}[htbp]
\centering
\renewcommand{\arraystretch}{1.2}
\begin{tabular}{cccccc}
\hline
Sample & Temp [K] & Time [h] & \thead{Incident\\ energy [J]} & \thead{Deposited\\ energy [J]} & Source \\ \hline\hline
DT  & 90  & $\approx 20$ & $\approx 1$ & --      & \ch{D2} \\ \hline
DT  & 183 & $\approx 20$ & $\approx 1$ & --      & \ch{D2} \\ \hline
DT  & 300 & $\approx 20$ & $\approx 1$ & --      & \ch{D2} \\ \hline\hline
DC1 & 300 & 23           & 3           & 1.2     & \ch{D2} \\ \hline
DC2 & 130 & 97           & 10          & 3.3     & \ch{D2} \\ \hline
DC3 & 80  & 124          & 10          & 2.9     & \ch{D2} \\ \hline
DC4 & 80  & 27           & 13          & 3.2     & \ch{D2} \\ \hline\hline
UC1 & 300 & 1.5          & 1200        & $< 0.5$ & UV CW   \\ \hline
UC1 & 300 & 12           & 9500        & $< 3.8$ & UV CW   \\ \hline
UC2 & 110 & 12           & 9500        & $< 3.8$ & UV CW   \\ \hline
UC2 & 300 & 110          & 87000       & $< 35$  & UV CW   \\ \hline
\end{tabular}
\caption{Experimental irradiation parameters for the thorium-doped (DT) and undoped (DC, UC) \ch{CaF2} samples. Exposure times and energies refer to individual irradiation runs. Incident energy refers to the total optical energy delivered to the crystal surface. Deposited energy refers to the estimated energy absorbed within the crystal bulk, derived from real-time transmission data for the DC samples, while conservatively estimated as $<0.04\%$ of the incident energy for the UC samples. Deposited energy is omitted for the initial DT series as in situ monitoring was not yet implemented.}
\label{tab:irradiation}
\end{table}

To eliminate potential cumulative effects from thermal cycling or repeated exposures, the experiment was repeated using five factory-polished, undoped VUV-grade \ch{CaF2} crystals from Korth Kristalle (labeled DC0 through DC4). Each crystal had a diameter of \SI{5}{\milli\meter} and a thickness of \SI{2}{\milli\meter}. Improvements to the vacuum system and cryopumping reduced the operating pressure for this series to \SI{3e-7}{\milli\bar}, and the downstream PMT was calibrated against a pyroelectric power meter to monitor the transmitted optical power during irradiation. Sample DC0 served as the non-irradiated reference, while DC1 through DC4 were each exposed once at a fixed temperature, as summarized in Table~\ref{tab:irradiation}. Sample DC1 was irradiated at \SI{300}{\kelvin} with \SI{3}{\joule} of incident energy. The cooled samples (DC2--DC4) were exposed to higher incident energies between \SI{10}{\joule} and \SI{13}{\joule}. Due to variations in the focusing mirror's reflectivity over the course of the campaign, exposure times varied (\SI{27}{\hour} to \SI{124}{\hour}) to achieve these doses. Because \ch{CaF2} transmits a large fraction of the broadband \ch{D2} light, the energy deposited in the crystal was estimated from in situ transmission data recorded during irradiation under the approximation that optical losses are dominated by absorption. From these measurements, the deposited energies were calculated to range from \SI{1.2}{\joule} to \SI{3.3}{\joule} (Table~\ref{tab:irradiation}). Since surface contamination also reduces transmission, the deposited energy may be overestimated. For DC4, PMT nonlinearity introduces additional uncertainty in the estimated deposited energy. Since surface contamination can accumulate during prolonged cryogenic exposure even under high vacuum~\cite{Guan:2025method}, the DC samples were cleaned with isopropanol after irradiation to distinguish reversible surface contamination from permanent crystal damage.

In addition to the broadband VUV exposures, we investigated damage induced by a CW UV laser system (Toptica TA-FHG pro) operating at \SI{297}{\nano\meter}, a wavelength relevant for two-photon excitation schemes of the \ch{^{229}Th} isomer~\cite{Kraemer:2026}. Two manually polished, undoped VUV-grade \ch{CaF2} crystals of \SI{4}{\milli\meter} thickness (labeled UC1 and UC2) were mounted in a dedicated vacuum setup at a base pressure of \SI{1e-7}{\milli\bar}~\cite{Schaden:2026}. The laser beam was focused to a spot diameter of about \SI{100}{\micro\meter}, delivering an optical power of \SI{220}{\milli\watt} to the sample. Optical losses in high-purity \ch{CaF2} at \SI{297}{\nano\meter} are dominated by surface Fresnel reflections rather than bulk absorption~\cite{Palik:1998}. Assuming that the internal transmission loss at \SI{297}{\nano\meter} does not exceed the value reported at \SI{248}{\nano\meter} ($0.1\%\,\text{cm}^{-1}$~\cite{Corning:2024manual}), we estimate an upper bound of \SI{0.04}{\percent} for the fraction of incident energy deposited in the \SI{4}{\milli\meter} crystal. Sample UC1 was irradiated at \SI{300}{\kelvin} in successive runs of \SI{1.5}{\hour} and \SI{12}{\hour}. To evaluate low-temperature suppression and long-term accumulation, sample UC2 was irradiated at \SI{110}{\kelvin} for \SI{12}{\hour} and subsequently re-irradiated at \SI{300}{\kelvin} for \SI{110}{\hour} (Table~\ref{tab:irradiation}). The transmission measurements were performed with a spectrometer slit width of \SI{100}{\micro\meter} and a \SI{500}{\micro\meter} aperture at the sample. The effective size of the spectrometer beam at the crystal was not determined.

\section{Results}

\begin{figure}[htbp]
    \centering
    \includegraphics[width=\linewidth]{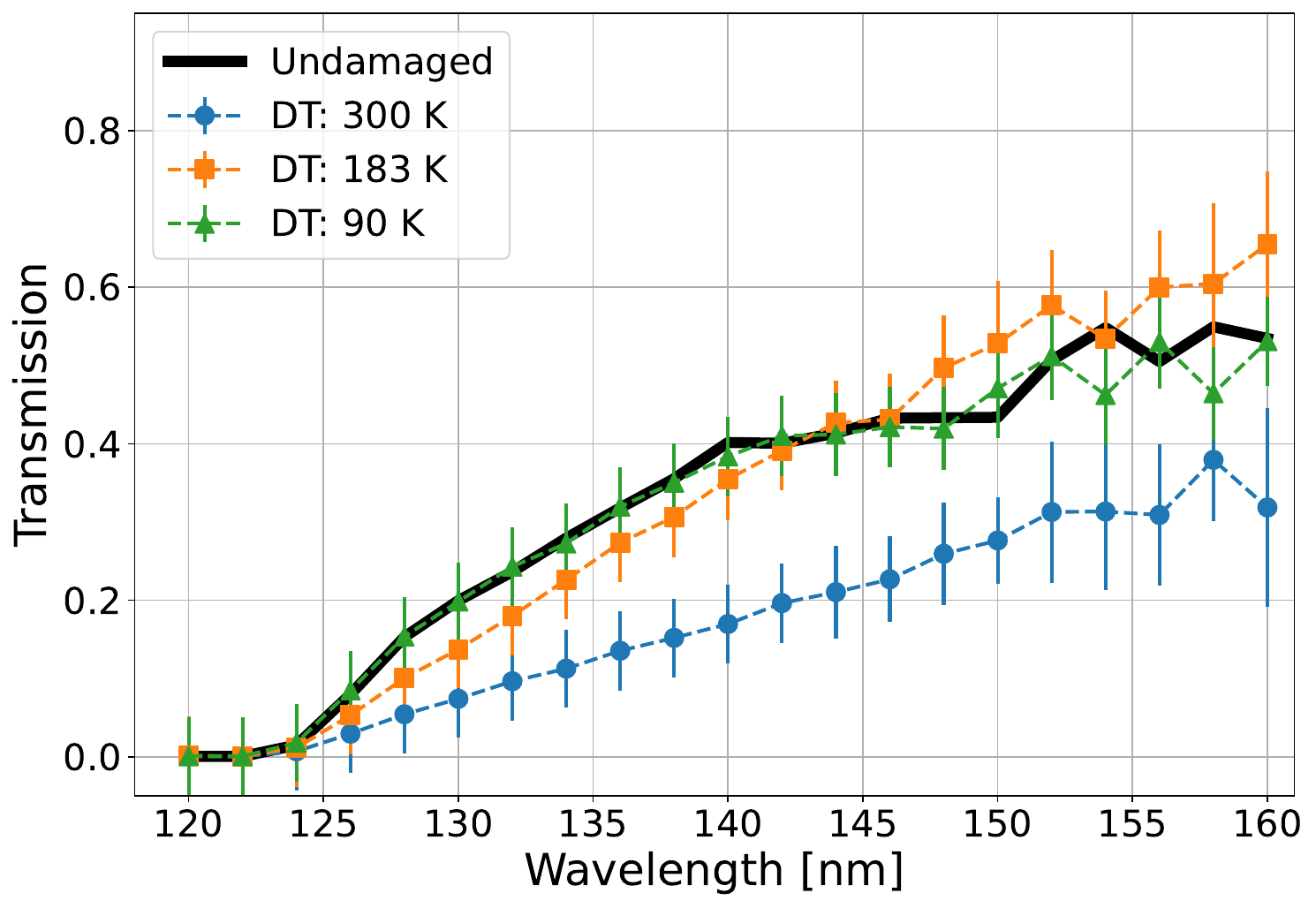}
    \caption{VUV transmission spectra of the \ch{^{232}Th}:\ch{CaF2} crystal (sample DT) before irradiation (black line) and following sequential \ch{D2} lamp exposures at \SI{90}{\kelvin} (green triangles), \SI{183}{\kelvin} (orange squares), and \SI{300}{\kelvin} (blue circles). Cooling to \SI{183}{\kelvin} and below significantly suppresses transmission loss, whereas room temperature exposure causes pronounced optical degradation across the VUV range. Error bars include statistical uncertainties and an estimated systematic uncertainty accounting for sample repositioning and spectrometer reproducibility.}
    \label{fig:DT_damage}
\end{figure}

We first evaluated the temperature dependence of VUV-induced damage in the \ch{^{232}Th}:\ch{CaF2} crystal (sample DT) under broadband \ch{D2} lamp illumination. As can be seen in Fig.~\ref{fig:DT_damage}, exposures at \SI{90}{\kelvin} and \SI{183}{\kelvin} caused no measurable change in transmission compared to the undamaged crystal across the entire spectral range. In contrast, irradiating the sample at \SI{300}{\kelvin} reduced the transmission at \SI{150}{\nano\meter} from approximately \SI{43}{\percent} to \SI{27}{\percent}. Although intermediate temperatures between \SI{183}{\kelvin} and \SI{300}{\kelvin} were not investigated, these measurements show that cooling the crystal to \SI{183}{\kelvin} or below significantly reduces VUV-induced optical degradation in \ch{^{232}Th}:\ch{CaF2}.

\begin{figure*}[t]
    \centering
    \includegraphics[width=\textwidth]{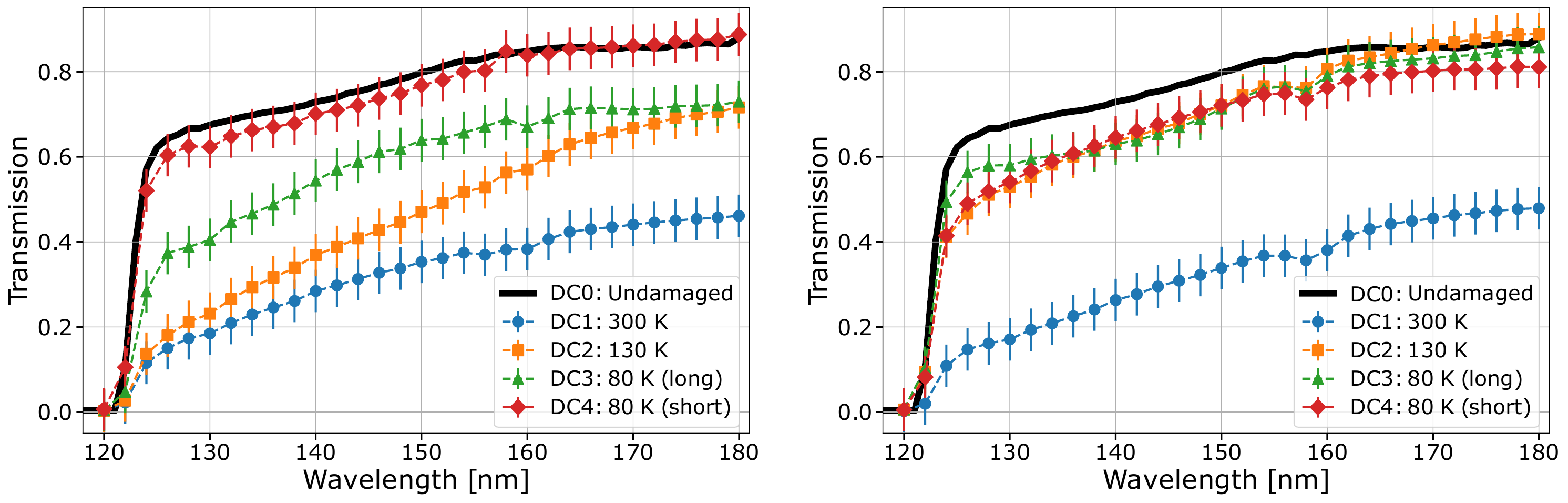}
    \caption{VUV transmission spectra of undoped \ch{CaF2} crystals before and after surface cleaning.
    \textbf{Left:} Post-irradiation transmission compared to the unexposed reference DC0 (black line). Sample DC1, irradiated at \SI{300}{\kelvin} (blue circles), shows severe transmission loss. Intermediate losses are observed for the cooled samples DC2 (\SI{130}{\kelvin}, orange squares) and DC3 (\SI{80}{\kelvin}, green triangles) following extended exposures (\SI{97}{\hour} and \SI{124}{\hour}). In contrast, DC4 (\SI{80}{\kelvin}, red diamonds) shows no discernible degradation after a shorter exposure of \SI{27}{\hour}, despite receiving a higher incident dose (\SI{13}{\joule}).
    \textbf{Right:} Transmission after cleaning the crystal surfaces with isopropanol. Samples DC2 through DC4 converge to a common transmission level near the reference, indicating that their initial loss was dominated by surface contamination. Sample DC1 exhibits no recovery, indicating permanent lattice damage.}
    \label{fig:Fig2_transmission}
\end{figure*}

A similar temperature dependence was observed for the undoped crystals, as shown in Fig.~\ref{fig:Fig2_transmission}~(left). Irradiating sample DC1 at room temperature caused severe degradation, reducing the transmission at \SI{150}{\nano\meter} from \SI{79}{\percent} to \SI{35}{\percent} despite having the lowest deposited energy (\SI{1.2}{\joule}). The cooled crystals DC2 (\SI{130}{\kelvin}) and DC3 (\SI{80}{\kelvin}), which absorbed roughly \SI{3}{\joule}, exhibited moderate transmission losses after their long irradiation runs (\SI{97}{\hour} and \SI{124}{\hour}). In contrast, DC4 (\SI{80}{\kelvin}) showed no measurable loss after a shorter \SI{27}{\hour} exposure, even though it received a comparable deposited energy (\SI{3.2}{\joule}) and the highest incident energy (\SI{13}{\joule}). Because DC2 through DC4 received comparable deposited energies, this difference suggests that the transmission loss in the cooled crystals is driven by the extended duration spent in the vacuum chamber rather than radiation dose, pointing to the gradual adsorption of residual water vapor and hydrocarbons on the cold crystal surfaces~\cite{Yao:2011,Guan:2025method}.

To test this hypothesis and separate surface contamination from potential crystal damage, all irradiated DC crystals were subsequently wiped with isopropanol. As shown in Fig.~\ref{fig:Fig2_transmission}~(right), cleaning substantially restored the transmission of DC2 and DC3, bringing all three cooled crystals (DC2--DC4) to a common transmission level across the spectrum. Below \SI{160}{\nano\meter}, the cleaned samples lie below the unexposed reference DC0. Because DC0 was not remeasured during this run and carries its own $\pm 0.05$ systematic uncertainty, this offset may arise from spectrometer drift between measurement runs or trace residue from the solvent wipe. Overall, the recovery of the cooled crystals shows that their initial transmission loss was dominated by removable surface contamination rather than bulk damage. In contrast, sample DC1 showed no recovery after cleaning and remained at \SI{35}{\percent} transmission, indicating that room temperature irradiation causes long-lived lattice damage.

\begin{figure}[!t]
    \centering
    \includegraphics[width=\linewidth]{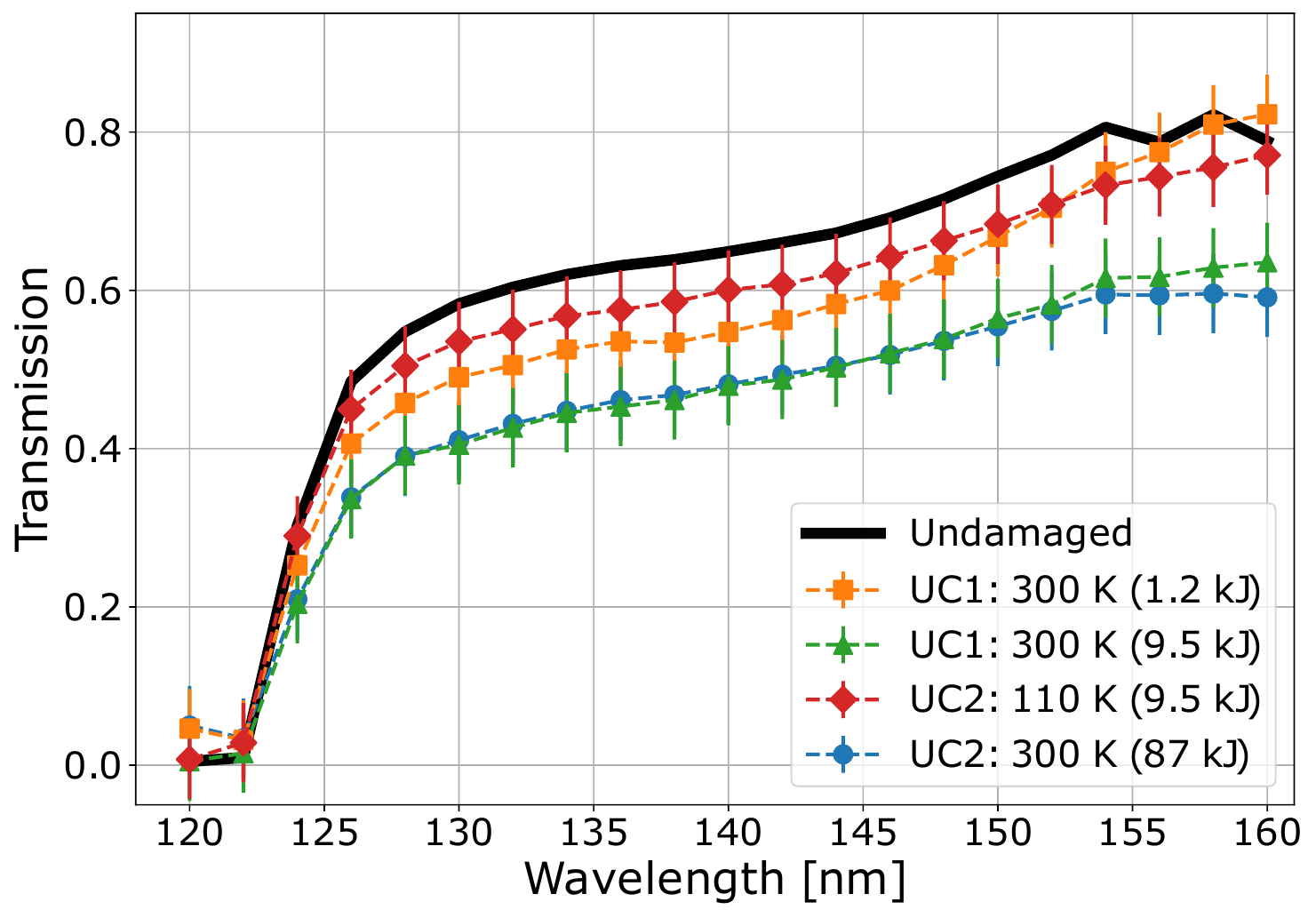}
    \caption{VUV transmission spectra of undoped \ch{CaF2} crystals before and after CW laser irradiation at \SI{297}{\nano\meter}. Sample UC1 shows minor transmission loss after \SI{1.5}{\hour} (\SI{1.2}{\kilo\joule}, orange squares) and substantial degradation after an additional \SI{12}{\hour} (\SI{9.5}{\kilo\joule}, green triangles) at room temperature. Sample UC2 irradiated at \SI{110}{\kelvin} for \SI{12}{\hour} (\SI{9.5}{\kilo\joule}, red diamonds) retains near-reference transmission. Subsequent room temperature re-irradiation of UC2 for \SI{110}{\hour} (\SI{87}{\kilo\joule}, blue circles) results in degradation comparable to the \SI{12}{\hour} run of UC1.}
    \label{fig:UV_damage}
\end{figure}

While the broadband \ch{D2} lamp spectrum extends to wavelengths below the VUV transmission edge of \ch{CaF2}, optical degradation was also observed under sub-bandgap CW laser irradiation at \SI{297}{\nano\meter} (Fig.~\ref{fig:UV_damage}). Irradiating sample UC1 at room temperature for \SI{1.5}{\hour} (\SI{1.2}{\kilo\joule} incident energy) produced only a minor reduction in transmission. However, an additional \SI{12}{\hour} of irradiation (\SI{9.5}{\kilo\joule}) caused substantial optical degradation, reducing the measured transmission at \SI{150}{\nano\meter} from \SI{75}{\percent} to \SI{56}{\percent}.

In contrast, sample UC2 irradiated for \SI{12}{\hour} at \SI{110}{\kelvin} retained a transmission comparable to the unexposed reference across the entire VUV range within experimental uncertainty. Sample UC2 was subsequently re-irradiated at room temperature for \SI{110}{\hour} (\SI{87}{\kilo\joule}) to investigate long-term behavior. The resulting transmission loss was comparable to that of UC1 after \SI{12}{\hour}. We note that the measured transmission represents a spatial average, which may underestimate the local transmission loss within the laser spot.

\section{Discussion}

The permanent bulk damage observed under irradiation and its suppression at low temperatures can be understood through the formation and differential diffusion of F- and H-center pairs~\cite{Kalashnikov:2007,Li:2020,Rix:2011,Beeks:2022}. Electronic excitation of the \ch{CaF2} lattice creates self-trapped excitons (STEs), which can decay non-radiatively into nearest-neighbor pairs consisting of an F-center (an electron trapped at a fluoride vacancy) and an H-center (an interstitial fluorine atom forming a molecular \ch{F2-} ion)~\cite{Williams:1976,Williams:1990}. At room temperature, F-centers have a high migration barrier of about \SI{0.9}{\electronvolt} and remain localized, whereas H-centers have a much lower barrier of \SI{0.27}{\electronvolt} and diffuse rapidly through the lattice~\cite{Rix:2011}. As mobile H-centers diffuse out of the irradiated volume, the remaining F-centers cannot recombine and instead accumulate within the beam path, persisting as color centers and clustering into stable defect structures. Cooling the crystal slows down H-center diffusion due to the exponential temperature dependence of the jump rate. Transport calculations indicate that this migration is strongly reduced below roughly \SI{180}{\kelvin}~\cite{Schaden:2026}, keeping H-centers largely confined within the irradiated spot over typical experimental timescales. This confinement allows them to recombine locally with F-centers, restoring the pristine lattice and emitting STE luminescence~\cite{Stellmer:2015} rather than forming permanent lattice damage. This qualitative picture agrees with our experimental results, where cooling to \SI{183}{\kelvin} and below suppressed bulk transmission loss in both thorium-doped and undoped crystals. Because \SI{183}{\kelvin} was the highest cooled temperature tested, damage suppression may remain effective at somewhat higher temperatures.

The similar damage behavior observed under both the broadband \ch{D2} lamp and the \SI{297}{\nano\meter} CW laser points to a common sub-bandgap excitation mechanism. While the \ch{D2} lamp emits primarily near \SI{160}{\nano\meter} (\SI{7.8}{\electronvolt}), the laser provides \SI{4.2}{\electronvolt} photons, both well below the \SI{11.8}{\electronvolt} electronic bandgap of \ch{CaF2}~\cite{Rubloff:1972}. At the continuous, moderate intensities used here, multiphoton excitation across the bandgap is expected to be negligible~\cite{Gorling:2005,Rix:2011}. Defect creation in both regimes is therefore likely driven by single-photon absorption via preexisting impurities or lattice defects that introduce states within the bandgap~\cite{Guesmi:2025}. The \SI{297}{\nano\meter} observations are consistent with defect-assisted absorption at \SI{4.2}{\electronvolt}, while cooling to \SI{110}{\kelvin} suppresses the resulting transmission loss.

These defect processes are directly relevant for operational solid-state \ch{^{229}Th}:\ch{CaF2} nuclear clocks~\cite{Zhang:2024,Ooi:2026,Toscani:2026,Huang:2026,Wang:2026}. In our room temperature measurements, an incident VUV energy of approximately \SI{1}{\joule} was sufficient to cause significant transmission loss across the VUV range. In current nuclear clock setups, incident CW VUV powers of approximately \SI{5}{\micro\watt} at \SI{148.4}{\nano\meter} have been reported~\cite{Huang:2026}, while VUV frequency comb spectroscopy can involve total optical powers on the order of \SI{100}{\micro\watt} at the crystal~\cite{Zhang:2024}. At these power levels, the incident optical energy reaches \SI{1}{\joule} within hours to a few days of irradiation. Even for sub-microwatt probe beams, incident energies on the order of \SI{1}{\joule} can accumulate over multi-week operating runs, making long-term defect accumulation an important consideration for clock stability.

Maintaining the crystal at lower temperatures provides a practical route to mitigate this progressive degradation. The temperature range in which we observed suppressed bulk damage ($\le\SI{183}{\kelvin}$) is close to the operational zero-crossing temperature near \SI{196(5)}{\kelvin} ($\approx -77\,^\circ\text{C}$), where the first-order temperature sensitivity of the D-center clock transition (line~b, $m=\pm 5/2 \rightarrow \pm 3/2$) vanishes ($\mathrm{d}\nu/\mathrm{d}T \approx 0$)~\cite{Higgins:2025,Ooi:2026}. If the suppression of bulk damage observed at \SI{183}{\kelvin} extends to the zero-crossing temperature, clock operation there could simultaneously eliminate first-order thermal frequency shifts and prevent optical degradation. Reaching this regime from room temperature requires a temperature drop of $\Delta T \approx \SI{100}{\kelvin}$, which is achievable in vacuum using commercial multi-stage thermoelectric (Peltier) coolers. This provides a compact, cost-effective path toward long-term, cryogen-free clock operation without the moving parts of mechanical cryocoolers.

\section{Conclusion and Outlook}

In summary, we investigated radiation-induced optical degradation in undoped and thorium-doped \ch{CaF2} under broadband VUV and \SI{297}{\nano\meter} UV illumination. By combining post-irradiation spectroscopy with surface cleaning, we distinguished reversible surface contamination from permanent crystal lattice damage, which is attributed to the formation and differential migration of F- and H-center pairs. While incident VUV energies on the order of \SI{1}{\joule} at room temperature cause significant transmission loss across the VUV spectrum, cooling the crystals to \SI{183}{\kelvin} or below suppresses measurable defect accumulation in both doped and undoped samples. This indicates that immobilizing interstitial H-centers promotes local defect recombination, thereby significantly mitigating optical degradation under sub-bandgap irradiation over the investigated exposure ranges. Additional transmission losses due to surface contamination can be reduced by improved vacuum conditions and cryogenic shielding~\cite{Guan:2025method}.

Future work should focus on systematic temperature mapping between \SI{183}{\kelvin} and \SI{300}{\kelvin} to identify the onset of measurable bulk damage and determine whether it remains suppressed at the \SI{196(5)}{\kelvin} zero-crossing temperature~\cite{Higgins:2025,Ooi:2026}. In addition to preserving optical transmission, cooling can also suppress laser- and X-ray-induced quenching of the \ch{^{229}Th} isomer~\cite{Guan:2025,Schaden:2025,Guan:2026}. Because color-center formation and isomer relaxation are both linked to defect and carrier dynamics in the host crystal, cooling provides a practical way to maintain transparency while controlling the effective isomer lifetime during long-term clock operation.

\vspace{-\baselineskip}
\begin{acknowledgments}
We acknowledge the tireless support for over a decade by Kurt Semmelroth, Rainer Apelt, and the scientific and technical staff of the Fraunhofer Institute for Integrated Systems and Device Technology IISB. We also thank Reinhard Uecker from the Institute for Crystal Growth for first explorations into Th:CaF$_2$ and invaluable advice. We are grateful to Mauro Tonelli and Eugenio Damiano from University of Pisa and the MEGA Materials team for sharing their experience and insights.  

This work has been funded by the European Research Council (ERC) under the European Union’s Horizon 2020 research and innovation programme (Grant Agreement No. 856415 and No. 101266822). The project 23FUN03 HIOC [Grant DOI: 10.13039/100019599] has received funding from the European Partnership on Metrology, co-financed from the European Union’s Horizon Europe Research and Innovation Program and by the Participating States. The research was supported by the Austrian Science Fund (FWF) [Grant DOI: 10.55776/F1004, 10.55776/J4834, 10.55776/PIN9526523, 10.55776/P33627, 10.55776/KIN4315625].
\end{acknowledgments}

\bibliography{references}
\end{document}